\pdfoutput=1
\documentclass[letterpaper,twocolumn,10pt]{article}

\usepackage{amsmath,amssymb}
\usepackage[hidelinks]{hyperref}
\usepackage{usenix2019_v3}
\definecolor{linkslate}{HTML}{1E4B6E}
\hypersetup{
  colorlinks=true,
  linkcolor=linkslate,
  citecolor=linkslate,
  urlcolor=linkslate
}
\usepackage[numbers,sort&compress]{natbib}
\usepackage{array}
\usepackage{booktabs}
\usepackage{cleveref}
\usepackage{graphicx}
\usepackage{xspace}

\graphicspath{{figures/}}
\newcommand{\system}{WattDelta\xspace}

\makeatletter
\def\@maketitle{\newpage
 \begin{center}%
  \vskip 0.5em
  {\Large\bf \@title \par}%
  \vskip 1.0em
  {\normalsize\rm
   \lineskip .4em
   \begingroup\hypersetup{linkcolor=black}\@author\endgroup\par}%
 \end{center}%
 \vskip 0.6em}
\makeatother

\crefformat{section}{\S#2#1#3}
\crefformat{subsection}{\S#2#1#3}
\crefformat{subsubsection}{\S#2#1#3}
\crefmultiformat{section}{\S#2#1#3}{ and~\S#2#1#3}{, \S#2#1#3}{, and~\S#2#1#3}
\crefname{figure}{Figure}{Figures}
\crefname{table}{Table}{Tables}
\crefname{equation}{Eq.}{Eqs.}

\begin{document}

\title{\Large\bf WattDelta: Power-Aware Speedup Prediction for GPU Kernels and Schedules}

\author{%
  {\normalsize
    Dongliang Huang$^{*}$, Junwei Feng, Jiahao Zhang, Chenyu Liang,\\
    Baowen Chen, Xiaoling Zhou, Chengru Song$^{\dagger}$, Yiqiao Liao$^{\dagger}$}\\[0.45em]
  {\normalsize\itshape KlingAI Research}%
}

\maketitle

\begin{abstract}
Operator-level engineering for large-scale machine learning (ML)---custom
kernels, epilogue fusions, and fine-grained scheduling---still relies almost
entirely on isolated microbenchmarks that treat kernel timings as independent
and additive. On modern datacenter GPUs operating against a binding board
power limit, however, on-board firmware periodically adjusts core frequency
from recent board power, coupling neighboring operators through a single
shared power budget. This power wall overturns three core assumptions of
isolated benchmarking: \emph{a slower locked-clock kernel can run faster
end-to-end}, \emph{a faster kernel can deliver zero system speedup} when a
layer locks onto the controller's sampling period, and \emph{execution order
alone changes both runtime and board energy} for identical work.

We present \system, a power-aware modeling framework that replaces scalar
isolated timings with locked-clock runtime and board-power curves. From these
curves, \system explains and predicts how candidate kernels, fusions, and
schedules interact through the shared power budget before running the target
composition. Across two datacenter GPU generations, \system ranks real
Transformer kernel designs with 92.2--99.3\% direction accuracy, predicts unseen short-window compositions within 0.5\%
median error, exposes a controller phase-locking plateau missed by static
baselines, and predicts 1,392 held-out schedules within 0.4\% median error.
\end{abstract}

\section{Introduction}
\label{sec:intro}

Training and serving large machine learning (ML) models depend heavily on
operator-level performance engineering. Kernel libraries, autotuners, and
compilers invest substantial effort in matrix multiplication (GEMM) tiling,
attention kernels, epilogue fusion, and operator
scheduling~\cite{quack,dao2022flashattention,guo2026coda}. Throughout this
software stack, design choices are guided by isolated kernel
measurements---short unthrottled bursts or locked-clock microbenchmarks---under
the implicit assumption that local latency savings add linearly at the
workload level.

Modern datacenter GPUs invalidate this assumption by default. Because compute
density has outpaced board electrical and thermal budgets, sustained ML
workloads run continuously against a binding board power cap: across tested
datacenter GPUs, a sustained bfloat16 (BF16) GEMM stabilizes near 57\% of its
unthrottled boost clock (\cref{sec:grounding}). Whenever the power limit
binds, on-board firmware periodically adjusts the streaming multiprocessor
(SM) clock from recent board power. Changing one operator's duration or energy
alters the frequency of neighboring operators, making kernel performance
fundamentally power-context dependent.

\begin{figure*}[t]
  \centering
  \includegraphics[width=\linewidth]{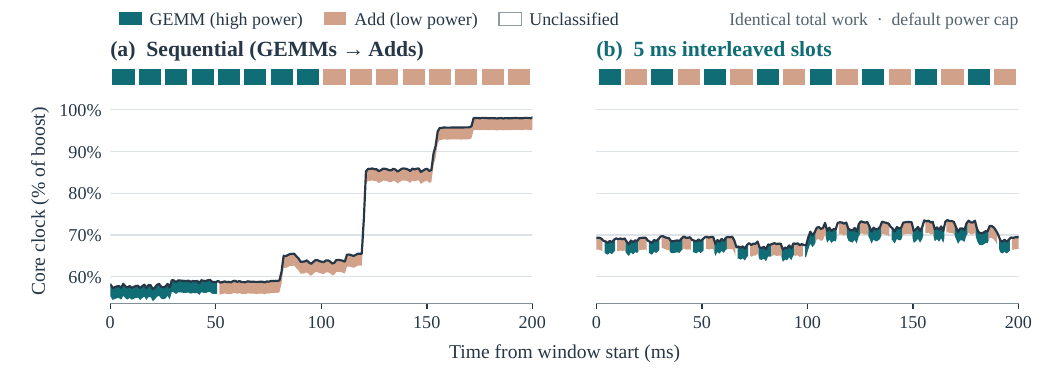}
  \caption{Execution order changes both performance and energy for identical
    work (4.8k BF16 GEMMs and 12k additions at default cap). Interleaving in
    5\,ms slots lifts one card's median GEMM clock by +18.6\% (58.1\% to
    69.0\% of boost), cutting elapsed time by 6.8\% and board energy by 4.3\%
    across a multi-GPU node. Bands classify operators from tensor and dynamic
    random-access memory (DRAM) activity (\cref{sec:meas}).}
  \label{fig:borrow}
\end{figure*}

Direct hardware characterization across two datacenter GPU generations reveals
three counterintuitive system behaviors that break isolated benchmarking:
\begin{enumerate}
  \item \emph{A slower kernel can be faster (\cref{sec:eval-design}).} At the
  power wall, energy per unit work outweighs cycle count, and off-critical-path
  memory traffic couples directly into compute speed via the shared power
  budget. On a real Transformer projection and multilayer perceptron (MLP)
  block, a zero-fusion vendor GEMM path beats complex custom epilogue fusion
  end-to-end despite losing at a locked clock, while extra off-chip traffic
  invisible at a locked clock (+0.12\%) drains shared board power and slows
  power-capped execution by 21.8--34.3\% across power caps.
  \item \emph{A faster kernel can deliver zero speedup
  (\cref{sec:eval-phaselock}).} When a full Transformer layer with causal
  FlashAttention lands near the firmware controller's sampling period, it
  locks onto the sampling grid and absorbs nearly all latency gains from
  verified kernel optimizations ($-0.03\%$ measured vs.\ $-1.88\%$ predicted
  by static summation), while phase alignment alone lifts baseline throughput
  by $+4.3\%$ over an adjacent larger batch size.
  \item \emph{Execution order changes performance and energy
  (\cref{fig:borrow,sec:eval-shortwindow,sec:eval-heldout}).} Because dynamic
  power scales convexly with frequency, interleaving heavy GEMMs and light
  additions in 5\,ms slots simultaneously cuts elapsed time by 6.8\% and board
  energy by 4.3\% with zero change to total work.
\end{enumerate}

Existing GPU power-management
systems~\cite{you2023zeus,choi2023envpipe,chung2024perseus,wu2026kareus,
luo2026phantom,coppock2025lithos,kypriotis2026powerweave} and cluster-level
capping frameworks~\cite{patel2024power,choukse2025power,li2020thunderbolt,
inadomi2015variability} treat frequency or power cap as an external control knob
rather than an endogenous output of firmware feedback at the cap, while energy
rooflines and steady-state GPU power
models~\cite{choi2013roofline,choi2014algorithmic,leng2013gpuwattch,
kandiah2021accelwattch,antepara2025energy,gregersen2024input,kim2015racing}
abstract away intra-workload controller dynamics. Concurrent studies document
chunked interleaving~\cite{schultheis2026trick}, linear history-window
frequency averaging~\cite{le2026empirical}, and short-kernel electrical
excursions~\cite{jain2026pacer}, while standalone at-cap benchmarking captures
single-operator throttling in isolation but misses cross-operator headroom
transfer, fusion discounting, and closed-loop phase locking.

We build \system, an offline performance prediction framework that turns these
power-wall behaviors into actionable kernel and schedule decisions before
deployment (\cref{sec:grounding,sec:model}). Rather than representing each
operator by a scalar duration, \system profiles its runtime and board power
once across locked clocks. From those curves, \system provides a concise local
return law for kernel design (\cref{sec:eval-design}), a hardware-agnostic
equilibrium model for short-window compositions and cross-generation
generalization (\cref{sec:eval-shortwindow}), and a closed-loop simulator for
longer schedules and periodic layers
(\cref{sec:eval-phaselock,sec:eval-heldout}).

\section{How the GPU Power Controller Couples Operators}
\label{sec:grounding}

Explaining why isolated timings fail requires understanding how the on-board
power controller regulates frequency. We characterize this mechanism on our
primary datacenter GPU architecture (multi-GPU servers under one production
driver build) and verify which properties generalize on a prior-generation
architecture.

\subsection{Hardware Limiters and the Periodic Control Loop}
\label{sec:ground-fw}

The primary datacenter GPU places its compute core voltage rail(s),
high-bandwidth memory (HBM), high-speed inter-GPU and PCI Express (PCIe)
interconnects, and fixed-voltage logic under one shared board power cap
$P_{\mathrm{cap}}$. Under sustained BF16 GEMM load at the default cap, tested
cards stabilize near 57\% of their unthrottled boost clock. Four hardware
limiters can constrain the SM clock. Starting from idle, a balanced BF16 GEMM
traverses three of them between sub-millisecond onset and roughly one second:
\emph{tensor-core derating} immediately steps boost frequency down by a fixed
margin at unchanged voltage; a fast \emph{peak-power limiter} (1--2\,ms) caps
instantaneous board power at a peak ceiling $c_{\mathrm{pk}}\,P_{\mathrm{cap}}$
and releases sub-millisecond when load ends; and an \emph{average-power
firmware loop} regulates steady-state board power on a fixed
tens-of-milliseconds cadence $T_{\mathrm{ctrl}}$. A fourth \emph{rail-current
limiter} stays slack under balanced compute but binds below $P_{\mathrm{cap}}$
if activity concentrates spatially.

In each evaluation cycle $k$, firmware reads board power $P_k$ and core-rail
power(s) $P_r$ ($r \in \mathcal{R}$, the set of core rails), and tracks
cumulative excess power $D_k = \sum_{i=k-N+1}^{k}(P_i - P_{\mathrm{cap}})$
over the past $N$ cycles. Using fixed repayment horizon $\beta$ and target-band
margin $\delta$, the controller sets a core power budget $B_k$ and picks the
highest discrete grid frequency $f^{\star}$ whose predicted core power fits
within $B_k$:
\begin{align}
  B_k &= \mathrm{clip}\bigl(P_{\mathrm{cap}} - D_k/\beta,\,
         (1{-}\delta)P_{\mathrm{cap}},\, (1{+}\delta)P_{\mathrm{cap}}\bigr) \nonumber\\
      &\quad - P_{\mathrm{non\text{-}core}},
         \label{eq:fw-budget}\\
  f^{\star} &= \max\Bigl\{ f : \textstyle\sum_{r\in\mathcal{R}}
         \bigl[L_r + w_r f V_r(f)^{\nu}\bigr] \le B_k \Bigr\},
         \label{eq:fw-freq}
\end{align}
where $P_{\mathrm{non\text{-}core}} = P_k - \sum_{r\in\mathcal{R}} P_r$ is
non-core board power, $L_r$ is rail $r$'s leakage estimate, $V_r(f)$ is its
voltage-frequency (V/F) table, $\nu > 1$ is the hardware voltage-power
exponent, and $w_r = (P_r - L_r)/(f_k V_r^{\nu})$ is the observed activity
factor at the current clock $f_k$ and voltage $V_r$. Output clock drops
immediately to $f^{\star}$ and recovers by half the remaining gap per cycle.
Across 4,795 internal firmware state reads covering 3,575 cycles (collected
via a thin driver shim on one server), \cref{eq:fw-budget} holds in every
cycle and \cref{eq:fw-freq} matches the exact grid step in 98.9\% of throttled
cycles.

\begin{figure}[t]
  \centering
  \includegraphics[width=\linewidth]{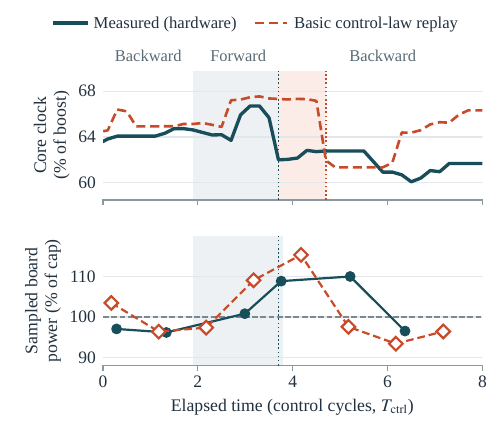}
  \caption{Measured hardware trace vs.\ basic control-law replay during a
    multi-layer Transformer sequence at the default cap. A power overshoot
    after the forward-to-backward transition triggers an SM clock drop,
    exposing an $\approx 0.8\,T_{\mathrm{ctrl}}$ handover lag captured by
    \cref{sec:model-closed}'s evaluation-timing model (omitted in this basic
    replay, leaving the tail slightly elevated past $6\,T_{\mathrm{ctrl}}$).}
  \label{fig:firmware-replay}
\end{figure}

Four physical consequences drive the coupling seen in real workloads. First,
because \cref{eq:fw-budget} subtracts non-core power (12--34\% of
$P_{\mathrm{cap}}$), every joule saved on HBM or interconnect returns directly
to compute cores. Second, the board power sensor uses a sub-cycle low-pass
filter and \cref{eq:fw-budget} integrates excess power over $N$ cycles, so
unused headroom transfers across neighboring operators within $T_{\mathrm{ctrl}}$
while periodic loads near $T_{\mathrm{ctrl}}$ can alias the sampler up to 12\%
above $P_{\mathrm{cap}}$. Third, dynamic power scales convexly as
$f\,V(f)^{\nu}$ above a lower voltage knee while an idle GPU still draws
17--23\% of $P_{\mathrm{cap}}$; in \cref{fig:borrow}, sequential additions run
near boost ($\approx 91\%\,P_{\mathrm{cap}}$) yet slow by less than 4\% at
$\approx 68\%$ of boost ($\approx 69\%\,P_{\mathrm{cap}}$), allowing 5\,ms
interleaving to boost GEMMs and save energy simultaneously. Fourth, silicon
variation gives each card a distinct V/F staircase; across multiple multi-GPU
servers, equal-clock energy explains 91\% of sustained-frequency variance,
separating cards in the same server by 2--6\% at the wall.

\subsection{Why Isolated Microbenchmarks Distort Measurement}
\label{sec:meas}

Measuring operators accurately under a power wall requires avoiding four common
pitfalls. Management libraries report the controller's clock \emph{limit}
rather than actual SM frequency, which droops 0.2--4\% under load; we instead
bracket kernel calls with a single-thread device stamp reading the global
nanosecond timer and SM cycle counter. Board energy counters update
asynchronously with sub-cycle jitter, and waiting for a tick after kernel
completion dilutes short runs with idle power; we therefore fit a linear slope
only across interior counter edges captured while the GPU stays 100\% loaded,
achieving 0.09\% back-to-back repeatability. Reading internal firmware state
takes up to one control cycle and can perturb timing, so all evaluation runs
execute without polling (verified within 0.1\% of polled diagnostics).
Finally, for phase attribution in \cref{fig:borrow}, hardware counters
separate GEMMs from additions by tensor and dynamic random-access memory
(DRAM) read activity.

Calibrating \cref{eq:fw-budget,eq:fw-freq} on isolated locked-clock operators
and replaying a multi-layer Transformer sequence (\cref{fig:firmware-replay})
matches total duration within 0.13\% (0.55\% median error across 36 runs),
while revealing an $\approx 0.8\,T_{\mathrm{ctrl}}$ transient handover lag
that our closed-loop model captures.

\subsection{Cross-Generation Behavior}
\label{sec:ground-crossgen}

To confirm that power-wall coupling is not specific to one chip's firmware, we
characterized an independent multi-GPU server of a prior-generation datacenter
GPU architecture with a lower power envelope. Its average-power control period
$T_{\mathrm{ctrl}}$ is several times longer than our primary GPU's, and its
voltage knee sits at a higher relative clock. Even with this large timescale
shift, the same physical behaviors hold: peak power caps near its peak ceiling
within 0.5--2\,ms, cards within a server diverge by 3.0\% at the wall, and
interleaving identical GEMMs and additions saves 3.4\% elapsed time and 2.1\%
board energy (+7.5\% median GEMM clock).

\section{Power-Coupled Operator Modeling}
\label{sec:model}

\system follows a three-stage offline workflow: locked-clock calibration,
power-aware modeling, and offline selection. Rather
than timing operators as isolated scalars, we profile each operator's duration
$t_i(f)$ and board power $P_i(f)$ across locked clocks (giving per-call energy
$e_i(f) = P_i(f) t_i(f)$). At the power wall, elapsed time satisfies
$T = E / (U P_{\mathrm{cap}})$, where $E$ is total board energy and
$U = \bar P / P_{\mathrm{cap}} \le 1$ for non-aliased schedules: software can
shorten $T$ only by filling low-power valleys (raising $U$) or cutting energy
per unit work (lowering $E$). Depending on how a workload's slot duration
compares to $T_{\mathrm{ctrl}}$, \system applies three progressive models.

\subsection{Local Return Law: Trading Cycles for Joules}
\label{sec:model-law}

Around an operating clock, let kernel speed scale with frequency as $f^{\alpha}$
and board power as $f^{\eta}$, defining the local elasticity ratio
$\kappa = \alpha / \eta$ (about 0.75--0.90 at default cap for compute-bound
kernels, rising above~1 below the voltage knee as voltage stops falling). Now
suppose a software change reduces a segment's unthrottled critical-path time
by fraction $\tau$ and its board energy by fraction $\varepsilon$. When the
segment remains power-bound before and after the edit, linearizing the
power-wall balance yields a single return law for fractional makespan change
(negative = speedup):
\begin{equation}
  \frac{\Delta T}{T} \;\approx\; -\,\bigl[(1-\kappa)\,\tau + \kappa\,\varepsilon\bigr].
  \label{eq:return-wall}
\end{equation}
Let $d = (E/T_{\mathrm{ref}})/P_{\mathrm{cap}}$ denote the unmodified
segment's power-demand ratio (with unthrottled runtime $T_{\mathrm{ref}}$),
defining its dimensionless power headroom below cap as $h = \max(0, -\ln d)$.
If the unmodified segment has positive power headroom $h$ below the cap, only
the excess $\tau - \varepsilon - h$ triggers throttling, giving
$\Delta T/T \approx -\tau + \kappa \max(0, \tau - \varepsilon - h)$ for
density-increasing edits ($\tau > \varepsilon$).

\Cref{eq:return-wall} directly explains why standard kernel tuning fails and
provides two hardware-agnostic design rules requiring only two locked-clock
measurements ($\approx 30$\,s/kernel):
\begin{itemize}
  \item \emph{Energy-weighted kernel ranking:} Ranking implementations $o$ of one
  operator at fixed $P_{\mathrm{cap}}$ is first-order equivalent to minimizing
  \begin{equation}
    J(o) \;=\; (1-\gamma)\,t(o) + \gamma\,\frac{e(o)}{P_{\mathrm{cap}}},
    \label{eq:jscore}
  \end{equation}
  where $t(o)$ and $e(o)$ are isolated runtime and board energy at the
  operating clock, with $\gamma = 0$ below the power wall and
  $\gamma \approx \kappa$ at the wall. Because $\kappa \ge 0.75$ at binding
  caps, $J(o)$ places 75--100\% weight on energy per unit work.
  \item \emph{Fusion discounting and design budgets:} Deleting or fusing a
  kernel whose average power was fraction $\pi = \varepsilon/\tau$ of baseline
  power returns only fraction $\rho = 1 - \kappa(1-\pi)$ of its locked-clock
  time at the wall, because removing low-power work ($\pi < 1$) withdraws
  borrowed headroom. Conversely, a memory-saving rewrite that adds locked-clock
  overhead $\tau_c$ breaks even once it cuts board energy by more than
  $\frac{1-\kappa}{\kappa}\tau_c$ (for $\kappa=0.77$, a 3\% locked slowdown
  breaks even at just 0.9\% energy savings). On the same GPU within one
  $T_{\mathrm{ctrl}}$ window, even off-critical-path energy savings accelerate
  critical-path kernels by $\kappa\varepsilon$, whereas removing work on a
  separate faster rank waiting at a barrier changes nothing.
\end{itemize}

\begin{figure*}[t]
  \centering
  \includegraphics[width=\linewidth]{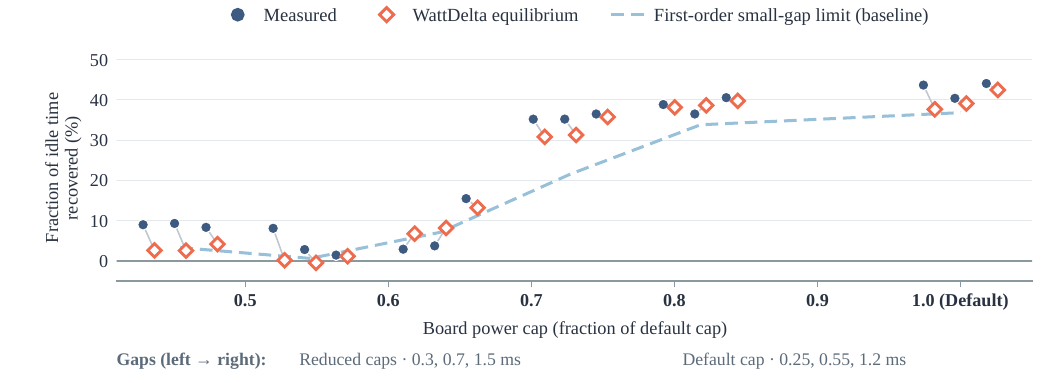}
  \caption{Idle-time recovery across power caps (node medians): \system's
    equilibrium model closely tracks measured finite-gap recovery
    (35.2--36.5\% near $0.7\times$ default cap, $\kappa=1.04$), whereas the
    first-order small-gap limit (dashed baseline, 21.6\%) underpredicts across
    finite frequency shifts. Recovery stays positive despite $\kappa > 1$
    because idle draws $\approx 23\%$ of board power ($\kappa(1-\pi)\approx
    0.80 < 1$), nearing zero only at a lower cap ($\kappa=1.47$).}
  \label{fig:idle-recovery}
\end{figure*}

Local linearization breaks down across large shifts ($>20\%$), cap sweeps
where $\kappa$ bends sharply (\cref{fig:idle-recovery}), arithmetic-bound
interleaved partners that slow with the shared clock, and slots approaching
$T_{\mathrm{ctrl}}/2$.

\subsection{Sub-Cycle Equilibrium: Why Interleaving Pays}
\label{sec:model-window}

When all operators and idle gaps repeat within $< T_{\mathrm{ctrl}}/2$, the
controller holds one steady-state clock limit $f^*$. Each operator $i$ (call
count $n_i$) is capped individually at its peak-power ceiling $f_i^{\max}$
(where $P_i(f_i^{\max}) \le c_{\mathrm{pk}}\,P_{\mathrm{cap}}$). Because board
power rises monotonically with frequency, $f^*$ is the unique solution to a 1D
equilibrium fixed point:
\begin{equation}
  \frac{\sum_i n_i\,e_i\bigl(\min(f^*, f_i^{\max})\bigr)}
       {\sum_i n_i\,t_i\bigl(\min(f^*, f_i^{\max})\bigr)}
  \;=\; P_{\mathrm{cap}}^{\mathrm{eff}},
  \label{eq:fixedpoint}
\end{equation}
where $P_{\mathrm{cap}}^{\mathrm{eff}}$ is the controller's effective
regulation level (slightly below nominal $P_{\mathrm{cap}}$, calibrated from
one sustained power-wall load). Indexing $(t_i, P_i)$ by the \emph{clock limit}
folds in kernel-specific frequency droop automatically. Bisecting
\cref{eq:fixedpoint} takes $<1$\,ms on CPU, handles arbitrary finite shares
and reduced-cap regimes (\cref{fig:idle-recovery}), and requires no firmware internals
(calibrating a multi-GPU server in 6.6\,min wall, or 20\,s/card via shape
transfer from another node).

\Cref{eq:fixedpoint} also explains why interleaving saves both time and
energy. Because dynamic power is strictly convex in frequency above the
voltage knee, running a heavy kernel at a low throttled clock and a light
memory-bound kernel near boost clock consumes strictly more total energy than
running both at one shared intermediate clock $f^*$ (by Jensen's inequality).
Lower total energy at the same power cap reduces elapsed time directly.

\subsection{Closed-Loop Simulation and Phase Locking}
\label{sec:model-closed}

For slots $\ge T_{\mathrm{ctrl}}/2$, host gaps, and periodic layers near
multiples of $T_{\mathrm{ctrl}}$, steady-state averaging misses transient
ramping and sampler aliasing. \system therefore simulates discrete controller
cycles from four measured components. First, it evaluates the hardware
limiters and control equations (\cref{eq:fw-budget,eq:fw-freq}) alongside the
sensor's low-pass response and slow rail-telemetry transient. Second, it loads
per-card discrete V/F staircases with intra-step clock-droop sawtooth and
temperature-dependent leakage separation. Third, it queries per-operator
locked-clock rate and per-rail power tables. Fourth, it applies a 3D
per-machine evaluation-timing map (ETM) indexed by clock-drop depth, active
non-tensor mix, and power activity to capture late handovers, skipped cycles,
and microcontroller jitter. Fixed firmware delay and sequencer constants
transfer across servers of the same GPU model without refitting, while each
target server fits its per-machine ETM and calibrates its cards and operators
locally.

When a periodic workload (such as stacked Transformer layers alternating
between attention and GEMM phases) has natural period $T_0$ near an integer
multiple of the control period,
\begin{equation}
  \bigl|\,T_0 - m\,T_{\mathrm{ctrl}}\,\bigr|
  \;\le\; \Delta_{\mathrm{lock}}\bigl(P_{\mathrm{cap}},\, \Delta P_{\mathrm{swing}}\bigr),
  \qquad m \in \mathbb{Z}^+,
  \label{eq:arnold}
\end{equation}
where $\Delta P_{\mathrm{swing}}$ is the intra-layer power swing and
$\Delta_{\mathrm{lock}}$ is the locking bandwidth, the sampling grid pulls the
layer onto a fixed phase offset. \Cref{eq:arnold} provides a qualitative
resonance criterion; the closed-loop simulator evaluates the exact locking
boundary numerically for each workload. Inside this resonance band, small
kernel speedups shift the heavy phase closer to the sampler edge, lowering
clock and pinning measured layer time near $m\,T_{\mathrm{ctrl}}$; meanwhile,
locking with the lower-power phase aligned to the sampler can push true board
power slightly above $P_{\mathrm{cap}}$ and raise baseline throughput relative
to off-resonance batch sizes (\cref{sec:eval-phaselock}).

\section{Evaluation}
\label{sec:eval}

We evaluate \system on multi-GPU servers around our three core findings and
the two modeling layers that capture them:
(1)~Why can a slower locked-clock kernel win end-to-end at the power wall,
and how does off-critical-path memory traffic couple into compute speed
(\cref{sec:eval-design})?
(2)~Why can verified kernel speedups deliver zero latency gain under
controller phase locking (\cref{sec:eval-phaselock})?
(3)~How accurately does \system's hardware-agnostic equilibrium model predict
sub-cycle operator coupling across compositions and GPU generations
(\cref{sec:eval-shortwindow}), and does its closed-loop model generalize to
arbitrary execution orders on a held-out server (\cref{sec:eval-heldout})?
Across these experiments, varying the board power cap serves as a controlled
probe of power-coupling causality and model generalization rather than a
standalone optimization target.

\paragraph{Baselines.}
Across our experiments, we compare \system against four baselines given
identical candidate kernels and inputs:
Short-Burst (\texttt{triton.autotune}-style, 25\,ms warmup and
100\,ms timing from idle at default cap);
Iso-Lock (steady-state runtime at a low unthrottled clock lock);
Iso-Wall (sum of standalone steady-state operator runtimes measured
at the target power cap);
and Le~et~al.~\cite{le2026empirical} (linear frequency averaging over
past window $W$, evaluated with both the published 80\,ms window and a
server-tuned $W^*=T_{\mathrm{ctrl}}$ with tuned idle-gap clock
$f_{\mathrm{idle}}$).

\subsection{Kernel Selection: A Slower Kernel Can Be Faster}
\label{sec:eval-design}

We construct a representative BF16 Transformer projection and MLP block
composed of common operators (linear projections, normalization, gated
activation, and residual additions). Around a \emph{Baseline} of custom tiled
GEMMs and high-parallelism memory ops, we compile 10 numerically verified
design paths spanning four axes:
(i)~GEMM tiling and implementation variants: \emph{No L2 Swizzle} (disabling
L2 tile swizzling), \emph{Smaller GEMM Tiles}, \emph{Low-Power Cooperative
Tiles}, and \emph{Vendor GEMM} (unfused vendor-library GEMMs that consume less
energy per unit work than our custom GEMM);
(ii)~operator fusions: \emph{Epilogue Fusion} (fusing GEMM with residual
addition~\cite{guo2026coda}) and \emph{Fused Residual+Norm};
(iii)~two \emph{Tuned Memory} variants that reduce occupancy on elementwise
and normalization memory ops to lower board power; and
(iv)~two combined paths contrasting custom GEMMs with epilogue fusion and
occupancy-tuned memory ops (\emph{Fused Epilogue + Tuned Memory}) against
zero-fusion vendor-library GEMMs with occupancy-tuned memory ops
(\emph{Vendor GEMM + Tuned Memory}).
All predictions were frozen with SHA-256 hashes from locked-clock calibration
before running two interleaved paired end-to-end rounds per GPU across all
cards on a node (round-to-round median repeatability 0.26--0.30\%).

\begin{figure*}[t]
  \centering
  \includegraphics[width=\linewidth]{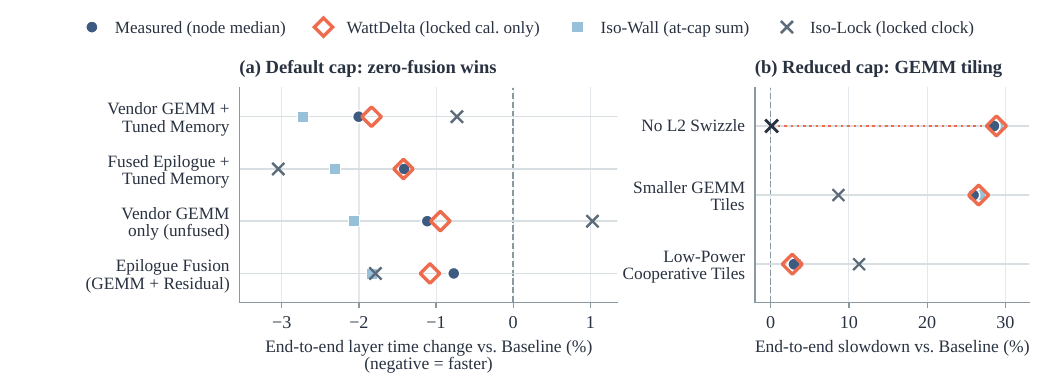}
  \caption{Locked-clock performance is not a reliable indicator of
    power-capped execution (node medians across a real Transformer block).
    (a)~At default cap, Iso-Lock picks \emph{Fused Epilogue + Tuned
    Memory} first and inverts \emph{Vendor GEMM}, whereas zero-fusion
    \emph{Vendor GEMM + Tuned Memory} wins end-to-end and is selected by
    \system from locked calibration alone. (b)~At a reduced cap,
    Iso-Lock misses the 28.5\% slowdown from \emph{No L2 Swizzle}
    (caused by off-critical-path HBM traffic draining shared power budget) and
    misranks \emph{Smaller GEMM Tiles} and \emph{Low-Power Cooperative Tiles},
    while \system tracks all three from locked curves alone. All 11 design
    paths are evaluated in \cref{tab:design-paths}.}
  \label{fig:design-paths}
\end{figure*}

\begin{table}[t]
\caption{Predictor comparison across all 11 Transformer layer design paths
(Baseline plus 10 variants; 409 non-tie pairs at default cap, 402 at reduced
cap, $|\Delta_{\mathrm{meas}}|\ge 0.30\%$). \system (Equilibrium) evaluates
both caps from one frozen locked-clock calibration to test cross-cap
generalization, while Iso-Wall measures standalone operators at each
cap. Selection slowdown reports mean per-card latency overhead over the oracle
choice; runtime error reports median absolute percentage error across all 11
paths and GPUs. Best values per column are bolded.}
\label{tab:design-paths}
\footnotesize
\renewcommand{\arraystretch}{1.14}
\setlength{\tabcolsep}{2.5pt}
\begin{tabular*}{\columnwidth}{@{\extracolsep{\fill}}lrrr@{}}
\toprule
 & Direction & Selection & Median Runtime \\
Method & Acc.\ (\%) & Slowdown (\%) & Error (\%) \\
\midrule
\multicolumn{4}{@{}l}{\emph{Default Cap}} \\
Short-Burst & 92.4 & 0.42 & 4.12 \\
Iso-Lock & 76.8 & 0.67 & 45.69 \\
Le et al.\ (Tuned) & 92.2 & 0.07 & 3.13 \\
Iso-Wall & \textbf{98.8} & \textbf{0.00} & \textbf{0.28} \\
\system (Equilibrium) & 92.2 & 0.36 & 0.88 \\
\midrule
\multicolumn{4}{@{}l}{\emph{Reduced Cap}} \\
Short-Burst & 90.3 & 0.88 & 28.04 \\
Iso-Lock & 74.1 & 1.42 & 10.14 \\
Le et al.\ (Tuned) & 77.9 & 0.67 & 2.56 \\
Iso-Wall & \textbf{99.8} & \textbf{0.00} & \textbf{0.83} \\
\system (Equilibrium) & 99.3 & \textbf{0.00} & 1.11 \\
\bottomrule
\end{tabular*}
\end{table}

\Cref{fig:design-paths} and \cref{tab:design-paths} demonstrate that kernel
performance is power-context dependent. Under locked clocks, Iso-Lock
picks \emph{Fused Epilogue + Tuned Memory} first and ranks the unfused
\emph{Vendor GEMM} as slower ($+1.03\%$). Under a binding power cap, however,
the zero-fusion \emph{Vendor GEMM + Tuned Memory} path beats \emph{Fused
Epilogue + Tuned Memory} on every card ($-2.00\%$, interquartile range (IQR)
$[-2.14\%, -1.76\%]$, vs.\ $-1.42\%$ at default cap; $-2.67\%$, IQR
$[-3.01\%, -2.55\%]$, vs.\ $-1.44\%$ at reduced cap), because lower GEMM
energy lifts operating frequency across the whole layer.

\paragraph{Memory--compute power coupling.}
\Cref{fig:design-paths}(b) exposes a broader system mechanism using
\emph{No L2 Swizzle} as a controlled locality probe: \emph{extra memory traffic
that sits entirely off the execution critical path still degrades compute
throughput under a power cap by stealing shared power budget and forcing SM
downclocking}. Hardware performance counters across the layer's five GEMMs
show that disabling L2 tile swizzle drops weighted L2 sector hit rate by
42.6\,pp (from 79.6\% to 37.0\%) and inflates total HBM traffic by
$4.47\times$ ($+347\%$; $5.31\times$ HBM reads, $+1.1\%$ writes), lifting
achieved DRAM bandwidth utilization from 19.9\% to 72.8\%---still below
saturation. Consequently, at an equal locked clock, layer runtime barely moves
($+0.12\%$, confirming that extra memory traffic is hidden off the critical
path), yet board power jumps $+24.4\%$ and per-layer board energy increases
$+24.5\%$. Once the board power limit binds (\cref{eq:fw-budget}), that
non-core memory power comes directly out of the compute-rail budget: firmware
slashes actual SM frequency by $-17.8\%$ at default cap down to $-25.9\%$ at
the lowest tested cap, turning a $+0.12\%$ locked difference into an escalating
$+21.8\%$ to $+34.3\%$ end-to-end slowdown across six tested power caps (from
default down to $\approx 0.55\times$ default). Strictly from locked-clock
curves, \system tracks this cross-cap slowdown within 0.12--0.59\,pp across
intermediate reduced caps and 1.57\,pp at default cap (underpredicting by
7.3\,pp only at the lowest cap, where SM clock falls below the lowest
calibration lock and static non-core power flattens $P(f)$). This confirms
that memory-locality optimizations act as first-class power-budget savers even
when bandwidth does not bottleneck execution.

\Cref{tab:design-paths} also clarifies where standalone at-cap measurement
(Iso-Wall) succeeds and where it breaks. At the default cap,
Iso-Wall achieves higher aggregate direction accuracy (98.8\% vs.\
92.2\%) and lower gain mean absolute error (MAE: 0.67 vs.\ 0.80 percentage
points, pp) because it directly observes single-operator throttling on
GEMM-dominated non-fusion pairs; \system predicts purely from locked-clock
curves, so its $\approx 0.5$\,pp residual splits per-card Top-1 choices evenly
between \emph{Vendor GEMM + Tuned Memory} and \emph{Fused Epilogue + Tuned
Memory} across cards separated by just 0.6\% (yielding 0.36\% mean selection
slowdown despite a majority pick of \emph{Vendor GEMM + Tuned Memory}). Yet
because Iso-Wall omits cross-operator headroom transfer, it still
overestimates fusion gains by $2.4\times$ on \emph{Epilogue Fusion},
$5.5\times$ on \emph{Fused Residual+Norm}, and $1.6\times$ on \emph{Fused
Epilogue + Tuned Memory}, whereas \system matches \emph{Fused Epilogue + Tuned
Memory} within 0.01\,pp. Under a reduced power cap used to verify causal
scaling and cross-cap generalization, the same locked-clock curves yield
99.3\% direction accuracy (0.55\,pp gain MAE, 0.00\% selection slowdown),
closely tracking Iso-Wall's cap-specific measurements while
preserving fusion discounting.

\paragraph{Cooperative variable-length attention redesign.}
We also applied \system to a production variable-length packed BF16 attention
redesign introducing cooperative multi-block key-value (KV) loading (verified
bit-exact across 160 checks and 480 default-cap runs on multiple multi-GPU
servers). Locked-clock timing promises a 9.7--10.2\% speedup, yet the
cooperative kernel draws 6--7\% more board power. At the default cap, firmware
lowers SM clock by roughly 7.5\%, narrowing actual speedup across five real
training shapes (including two unseen shapes on a held-out multi-GPU server)
to 4.6--5.3\%. Frozen pre-run, \system predicted 4.9--5.1\% across all five
shapes (within 0.29\,pp), preventing a $2\times$ overestimate before training
integration.

\subsection{Phase Locking: A Faster Kernel Can Deliver Zero Speedup}
\label{sec:eval-phaselock}

\begin{figure*}[t]
  \centering
  \includegraphics[width=\linewidth]{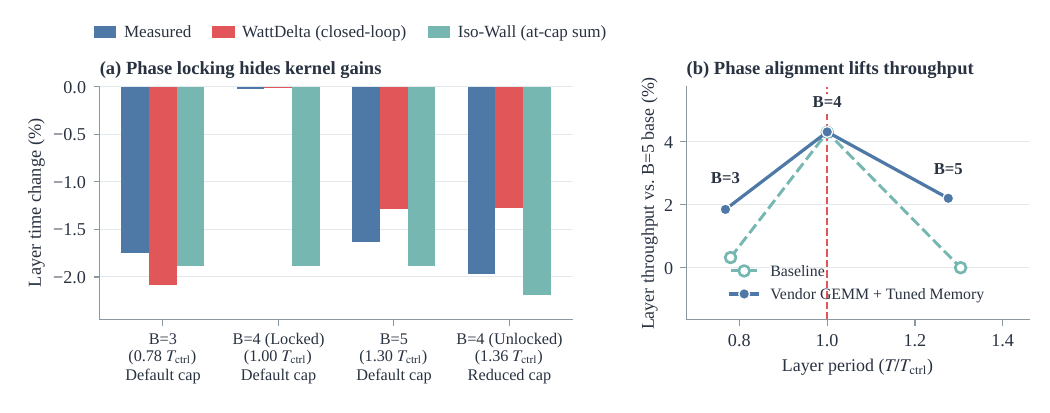}
  \caption{A faster kernel does not necessarily deliver a faster system (full
    Transformer layer with causal FlashAttention across a multi-GPU node).
    (a)~End-to-end layer speedup for \emph{Vendor GEMM + Tuned Memory} vs.\
    \emph{Baseline} across four regimes: off resonance ($B{=}3$, $B{=}5$, or
    unlocked at reduced cap), measured speedup ($-1.63\%$ to $-1.97\%$),
    \system's closed-loop model, and Iso-Wall all agree; at $B{=}4$
    and default cap ($1.00\,T_{\mathrm{ctrl}}$), phase locking collapses
    measured speedup to $-0.03\%$ (\system predicts $-0.02\%$), whereas
    Iso-Wall remains blind ($-1.88\%$). (b)~Simultaneously, phase
    alignment at $B{=}4$ lifts baseline throughput $+4.3\%$ above $B{=}5$.}
  \label{fig:phaselock}
\end{figure*}

Adding causal FlashAttention to the same Transformer design paths reveals a
system-level regime where every static predictor, including Iso-Wall,
breaks down (\cref{fig:phaselock}). We evaluate the full layer across
micro-batch sizes $B \in \{3, 4, 5\}$ at the default cap and $B{=}4$ at a
reduced cap across all cards on a node (two interleaved rounds per GPU).

\begin{table*}[t]
\caption{Sub-cycle ($<T_{\mathrm{ctrl}}/2$) composition decisions evaluated as
node medians across Fusion \& Interleave (9 pairs) and Locality (7 pairs).
Direction accuracy measures sign agreement across pairs; gain error reports
median absolute percentage-point error. \system (Equilibrium) is evaluated
pre-run from locked-clock curves, while baselines are evaluated post-hoc. Best
values per row are bolded.}
\label{tab:shortwindow}
\footnotesize
\renewcommand{\arraystretch}{1.14}
\setlength{\tabcolsep}{5pt}
\begin{tabular*}{\textwidth}{@{\extracolsep{\fill}}llrrrrr@{}}
\toprule
 & & \multicolumn{2}{c}{Isolated} & \multicolumn{2}{c}{Le et al.} & \system \\
\cmidrule(lr){3-4}\cmidrule(lr){5-6}\cmidrule(l){7-7}
Benchmark & Metric & Iso-Lock & Iso-Wall & 80\,ms & Tuned & Equilibrium \\
\midrule
Fusion \& Interleave & Direction Acc.\ (\%) & 66.7 & 66.7 & \textbf{100.0} & \textbf{100.0} & \textbf{100.0} \\
 & Gain Error (pp) & 2.69 & 2.14 & 4.16 & 4.16 & \textbf{0.09} \\
\midrule
Locality & Direction Acc.\ (\%) & 57.1 & 71.4 & 85.7 & 85.7 & \textbf{100.0} \\
 & Gain Error (pp) & 2.23 & 1.17 & 1.33 & 1.33 & \textbf{0.11} \\
\bottomrule
\end{tabular*}
\end{table*}

Off resonance at $B{=}3$ ($0.78\,T_{\mathrm{ctrl}}$) and $B{=}5$
($1.30\,T_{\mathrm{ctrl}}$), \emph{Vendor GEMM + Tuned Memory} reliably cuts
layer time by $-1.75\%$ (IQR $[-1.89\%, -1.70\%]$) and $-1.63\%$ (IQR
$[-2.03\%, -1.35\%]$). At $B{=}4$ under the default cap, however, alternating
lower-power attention and heavy GEMMs lands the layer period squarely on
$1.00\,T_{\mathrm{ctrl}}$ (\cref{eq:arnold}). Across every card on the node,
baseline and optimized layers alike pin at $1.000\,T_{\mathrm{ctrl}}$:
measured speedup for \emph{Vendor GEMM + Tuned Memory} collapses to $-0.03\%$
(IQR $[-0.22\%, +0.01\%]$), converting latency gains entirely into lower board
power below cap. Static summation misses this completely: Iso-Wall
predicts $-1.88\%$ for \emph{Vendor GEMM + Tuned Memory} and underestimates
the \emph{No L2 Swizzle} slowdown by 7.1\,pp as \emph{No L2 Swizzle} breaks
out of phase lock. Lowering the cap into the reduced regime shifts $B{=}4$ off
resonance ($1.36\,T_{\mathrm{ctrl}}$) and immediately restores $-1.97\%$
speedup, confirming that controller phase locking rather than a kernel issue
caused the gain collapse.

Driven strictly by locked-clock curves, \system's closed-loop model predicts
this exact $1.000\,T_{\mathrm{ctrl}}$ pinning ($-0.02\%$). \Cref{fig:phaselock}
thus exposes a dual operational takeaway: benchmarking kernel edits at a
phase-locked batch size hides genuine speedups and risks discarding superior
kernels, while phase alignment itself raises baseline throughput at $B{=}4$ by
$+4.2\%$ per-GPU median (range $+1.0\%$ to $+5.9\%$; $+4.3\%$ ratio of node
medians in \cref{fig:phaselock}(b)) over $B{=}5$.

\subsection{Sub-Cycle Coupling and Cross-Generation Validation}
\label{sec:eval-shortwindow}

\begin{table*}[t]
\caption{Held-out server schedule selection and runtime accuracy using identical
per-card tables. Schedule selection covers 13 same-work groups (81 non-tie
pairs with $|\Delta_{\mathrm{meas}}|\ge 0.30\%$ and 17 ties with
$|\Delta_{\mathrm{meas}}|<0.30\%$; node means). Gain error reports median /
maximum absolute percentage-point error; false alarms count ties predicted as
$\ge 1\%$ change; selection slowdown reports mean / maximum overhead over the
fastest schedule. Runtime error reports median / p90 absolute percentage error
across all six sealed stages ($n=1{,}392$) and the production replay subset
($n=400$). Best values per row are bolded (0 false alarms is trivial when a
predictor outputs exact ties).}
\label{tab:heldout}
\footnotesize
\renewcommand{\arraystretch}{1.14}
\setlength{\tabcolsep}{5pt}
\begin{tabular*}{\textwidth}{@{\extracolsep{\fill}}lrrrrrr@{}}
\toprule
 & \multicolumn{2}{c}{Isolated} & \multicolumn{2}{c}{Le et al.} & \multicolumn{2}{c}{\system} \\
\cmidrule(lr){2-3}\cmidrule(lr){4-5}\cmidrule(l){6-7}
Metric & Iso-Lock & Iso-Wall & 80\,ms & Tuned & Equilibrium & Closed-loop \\
\midrule
\multicolumn{7}{@{}l}{\emph{Schedule Selection}} \\
Direction Acc.\ (\%) & 0.0 & 0.0 & 54.3 & 64.2 & 0.0 & \textbf{95.1} \\
Gain Error (pp) & 1.07 / 4.47 & 1.07 / 4.47 & 1.89 / 14.00 & 3.37 / 20.44 & 1.07 / 4.47 & \textbf{0.33 / 0.93} \\
False Alarms & \textbf{0} & \textbf{0} & 6 & 12 & \textbf{0} & \textbf{0} \\
Selection Slowdown (\%) & 0.95 / 2.50 & 0.95 / 2.50 & 1.34 / 3.78 & 0.99 / 3.78 & 0.95 / 2.50 & \textbf{0.03 / 0.36} \\
\midrule
\multicolumn{7}{@{}l}{\emph{Runtime Accuracy}} \\
Runtime Error, All (\%) & 17.8 / 33.3 & 1.16 / 6.93 & 4.20 / 11.9 & 3.01 / 11.3 & 1.14 / 3.90 & \textbf{0.37 / 1.09} \\
Runtime Error, Replays (\%) & 26.4 / 36.4 & 0.89 / 5.11 & 3.19 / 7.20 & 2.76 / 6.16 & 1.51 / 3.90 & \textbf{0.29 / 0.80} \\
\bottomrule
\end{tabular*}
\end{table*}

We next validate \system's hardware-agnostic equilibrium model
(\cref{eq:fixedpoint}) on sub-cycle compositions ($<T_{\mathrm{ctrl}}/2$)
where neighboring operators share one steady-state frequency through the board
power cap.

\Cref{tab:shortwindow} shows that \system's equilibrium model accurately
captures both fusion/interleaving and memory-locality coupling. On fusion and
interleaving pairs, linear frequency averaging (Le~et~al.) gets the
ordering direction right but misprices gains by 4.16\,pp because it ignores
convex power conservation, while isolated baselines miss a third of pair
directions and incur 2.14--2.69\,pp error; \system cuts gain error to
0.09\,pp. On locality pairings---where a locality-tuned addition slowed 1.2\%
standalone cuts board power by 18.8\% and speeds up a paired GEMM+add by
2.3--3.7\%---only \system predicts all seven pairs correctly (0.11\,pp median
error), reinforcing that off-critical-path energy savings accelerate compute
neighbors. The same equilibrium model captures collective overlaps
(overlapping a 768\,MiB all-gather under two GEMMs saves 19\% locked vs.\
8.3\% at default cap, predicted as 6.4\%, with 0.8\% median error across 15
arrangements). Across 77 short-window arrangements spanning reduced to default
caps used to test model generalization, median runtime error is 0.51\% with
local calibration (6.6\,min wall vs.\ 18\,min for direct benchmarking) and
0.64\% using a single 20\,s/card shape anchor transferred from another server.

\paragraph{Cross-generation validation.}
To verify that power-wall coupling and \cref{eq:fixedpoint} are not specific
to one GPU architecture, we pre-registered and froze predictions of the
equilibrium model (zero firmware internals) across 133 unseen short-window
compositions (idle gaps, fusions, and mixed arrangements across a multi-GPU
node) on the prior-generation architecture from \cref{sec:ground-crossgen}.
\system achieved 0.50\% median runtime error (0.44\% with an adapted
low-clock curve), outperforming Iso-Wall (2.24\% median, 10.8\% p90),
Le~et~al.'s 80\,ms window (1.74\% median), and Iso-Lock
(7.54\% median). Only at deeply reduced caps below that architecture's voltage
knee, where locked-clock and limiter-throttled behavior diverge, did error
rise to 1.7--4.4\%, delineating the equilibrium model's operating boundary.

\subsection{Execution Order: Held-Out Schedules}
\label{sec:eval-heldout}

To validate cross-server transfer of \system's closed-loop model
(\cref{sec:model-closed}) on execution-order changes across all slot lengths,
we executed a sealed six-stage benchmark on an independent held-out multi-GPU
server (1,392 runs): structured and random micro-schedules, 60\,s stability
runs, and 400 long-context production operator replays, plus five
never-calibrated reduced power caps to verify cross-cap generalization. Before
unsealing, we recorded hashes for all model files, prediction files (six
stochastic seeds per candidate), and 143 resonance flags (all retained in
every metric; 464 runs executed strictly post-hash, 384 underway, and 544
operationally sealed with raw telemetry logs kept unopened until after hash
recording). Restricting strictly to the 464 post-hash runs yields an even
lower 0.31\% median runtime error and 0.85\% p90 (93.3\% within 1\%),
confirming zero evaluation leakage.

\begin{figure}[t!]
  \centering
  \includegraphics[width=0.88\linewidth]{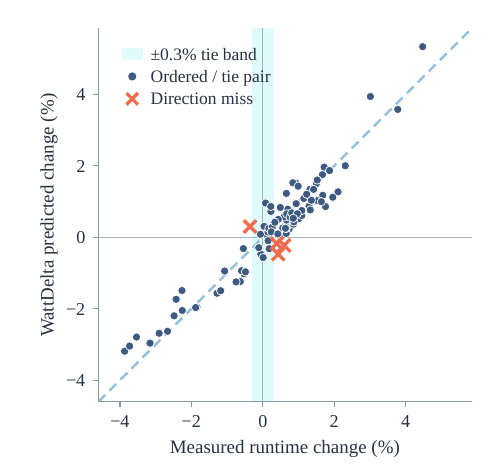}
  \caption{Predicted vs.\ measured runtime changes on the held-out server (13
    same-work groups, 98 pairs, node means; negative = speedup). Gray band:
    $\pm 0.30\%$ ties (17 pairs, 0 false alarms). \system orders 77/81 non-tie
    pairs correctly; all four direction misses fall within $\le 0.60\%$.}
  \label{fig:heldout-pairs}
\end{figure}

\Cref{fig:heldout-pairs} and \cref{tab:heldout} confirm that \system's
closed-loop model accurately predicts how execution order changes runtime
across servers. On same-work slot-length reorderings, isolated timing and the
steady-state equilibrium model structurally predict exact ties (yielding 0\%
direction accuracy and zero false alarms trivially), while linear frequency
averaging (Le~et~al.) ignores convex power conservation and triggers
6--12 false alarms. \system's closed-loop model achieves 95.1\% non-tie
direction accuracy (77/81 pairs) with zero false alarms and 0.03\% mean
selection slowdown, plus 0.38\% median runtime error across the five unseen
power caps. Retrospective evaluation on the development server (11 groups, 86
non-tie / 13 tie pairs, 1,264 runs; node medians) is consistent: \system's
closed-loop model reaches 100.0\% direction accuracy, 0.47\,pp median gain
error, zero false alarms, 0.02\% mean selection slowdown, and 0.31\% median
runtime error (vs.\ 55.8\% direction accuracy, 6 false alarms, and 1.46\%
selection slowdown for tuned Le~et~al.). Slicing 60\,s runs into
10\,s windows shows only 0.14--0.22\% root-mean-square (RMS) within-run
scatter, confirming that residual error is systematic rather than measurement
noise. Full closed-loop calibration of a fresh server takes 33.8--39.4\,min
wall and scores candidates on CPU in seconds, amortizing direct node-level
benchmarking (10.1\,s/candidate) after roughly 235 schedule evaluations.

\section{Discussion and Conclusion}
\label{sec:limits}

\subsection{Implications for ML Systems Builders}
Our three counterintuitive findings suggest concrete adjustments for
power-walled GPU engineering. First, because a slower locked-clock kernel can
run faster at the wall, kernel libraries and autotuners should log board
energy alongside runtime and rank candidates by $J(o)$ (\cref{eq:jscore})
rather than locked-clock latency; reducing off-critical-path HBM traffic via
memory locality yields large wall-clock gains through memory--compute power
coupling, often outperforming complex epilogue fusion. Second, because a faster kernel
can deliver zero system speedup under phase locking, teams evaluating
end-to-end kernel edits should check whether the target layer's period sits
near a multiple of $T_{\mathrm{ctrl}}$ and validate across at least two batch
sizes or power caps. Third, because execution order governs both speed and
energy, compilers and schedulers should interleave heavy compute and light
memory operators within $T_{\mathrm{ctrl}}$ rather than grouping phases
coarsely, using \system's lightweight equilibrium model as a first-pass filter
before full closed-loop calibration.

\subsection{Limitations}
Four boundaries govern \system's current scope. First, while the return law
and equilibrium model require no firmware internals and validate across two
GPU generations, closed-loop timing covers our primary architecture under one
production driver across multiple multi-GPU servers; porting closed-loop
dynamics to other cooling envelopes, vendors, or future firmware remains
future work. Second, because silicon variation separates cards by 2--6\% at
the wall, each target server calibrates its cards and operators (plus a
per-machine ETM for closed-loop simulation). Third, near $m\,T_{\mathrm{ctrl}}$,
individual cards can exhibit stochastic bistable lock durations (jumps up to
3.7\%). Fourth, embedding \system's scoring rule and resonance detector
directly inside a production compiler or distributed runtime under
multi-stream autograd and multi-node collectives is future work.

\subsection{Conclusion}
\label{sec:conclusion}

Under a modern GPU power wall, isolated operator timings break down in three
fundamental ways: a slower locked-clock kernel can run faster, a faster kernel
can deliver zero speedup under phase locking, and execution order alone
changes both performance and energy. By replacing scalar timings with
locked-clock time and board-power curves, \system turns these
power-wall dynamics into offline, actionable design budgets, cross-generation
equilibrium predictions, and closed-loop schedule selection.

\renewcommand{\bibfont}{\fontsize{8.5}{9.7}\selectfont}
\setlength{\bibsep}{0.6pt plus 0.3pt}
\bibliographystyle{plainnat}
\bibliography{references}

\end{document}